\pdfoutput=1  % serve per imporgli di andare in pdflatex, utile quando ci sono figure grosse in .eps, e arXiv chiede di convertirle in .pdf per farlo compilare in pdflatex

\def\sf{\sin f}
\def\cf{\cos f}
\def\su{\sin u}
\def\cu{\cos u}

\def\bds#1{\mathbf{#1}}
\def\acap{\\ \nonumber \\}

\def\rfr#1{Equation\,(\ref{#1})}
\def\rfrs#1#2{Equations\,(\ref{#1})--(\ref{#2})}

\def\Rfrs#1#2{Equations\,(\ref{#1})--(\ref{#2})}

\def\dert#1#2{\frac{{{\mathit{d}}}{#1}}{{{\mathit{d}}}{#2}}} 
 
\def\eqi{\begin{equation}}
\def\eqf{\end{equation}}
\def\eqia{\begin{eqnarray}}
\def\eqfa{\end{eqnarray}}
\def\rp#1#2{\frac{#1}{#2}}
\def\lb#1{\label{#1}}

\def\bds#1{\boldsymbol{#1}}
\def\nk{n_\mathrm{K}}

\def\ee{e^2}
\def\ume{1 - \ee}
\def\sqe{\sqrt{\ume}}

\def\ton#1{\left(#1\right)}
\def\qua#1{\left[#1\right]}
\def\grf#1{\left\{#1\right\}}
\def\ang#1{\left\langle #1\right\rangle}

\documentclass[a4paper, 11pt]{article}

\usepackage[english]{babel}
\usepackage[LGR,T1]{fontenc}
\usepackage[utf8]{inputenc}
\usepackage{w-greek}
\usepackage[nointegrals]{wasysym}
\usepackage{authblk}
\usepackage{abstract}
\usepackage{amsmath}
\usepackage{amsthm}
\usepackage{amscd}
\usepackage{amssymb}
\usepackage{dsfont}
\usepackage{xcolor}
\usepackage{graphicx}
\usepackage{epsfig}
\usepackage{xr-hyper}
\usepackage[pdfstartview=XYZ,
bookmarks=true,
colorlinks=true,
linkcolor=blue,
urlcolor=blue,
citecolor=blue,
pdftex,
bookmarks=true,
linktocpage=true, % makes the page number as hyperlink in table of content
hyperindex=true
]{hyperref}
\usepackage{starfont}
\usepackage{txfonts}
\usepackage[mathlines]{lineno}
\usepackage{tabularx}
\usepackage{booktabs}
\usepackage{fontawesome5}
\usepackage{pgfplots}
\pgfplotsset{compat=1.18}

\usepackage[round]{natbib} % per le ref con i nomi e le parentesi tonde
\newcommand*\patchAmsMathEnvironmentForLineno[1]{%
  \expandafter\let\csname old#1\expandafter\endcsname\csname #1\endcsname
  \expandafter\let\csname oldend#1\expandafter\endcsname\csname end#1\endcsname
  \renewenvironment{#1}%
     {\linenomath
      \postdisplaypenalty=0               % Elimina il numero extra a fine blocco
      \advance\linenopenalty by 10000     % Ignora i ritorni a capo vuoti standard
      \def\LN@bmath{}                    % Disattiva l'ancoraggio sulle righe vuote
      \csname old#1\endcsname}%
     {\csname oldend#1\endcsname\endlinenomath}%
}
\newcommand*\patchBothAmsMathEnvironmentsForLineno[1]{%
  \patchAmsMathEnvironmentForLineno{#1}%
  \patchAmsMathEnvironmentForLineno{#1*}%
}
\AtBeginDocument{%
  \patchBothAmsMathEnvironmentsForLineno{align}%
  \patchBothAmsMathEnvironmentsForLineno{flalign}%
  \patchBothAmsMathEnvironmentsForLineno{alignat}%
  \patchBothAmsMathEnvironmentsForLineno{gather}%
  \patchBothAmsMathEnvironmentsForLineno{multline}%
}
\allowdisplaybreaks[1]

\makeatletter
\DeclareRobustCommand\ref{%
    \@ifstar\@refstar\T@ref
  }%
  \DeclareRobustCommand\pageref{%
    \@ifstar\@pagerefstar\T@pageref
  }%
 \makeatother

\DeclareSymbolFont{greekletters}{LGR}{\familydefault}{m}{n}
\DeclareMathSymbol{\qA}{\mathord}{greekletters}{65}
\DeclareMathSymbol{\qB}{\mathord}{greekletters}{66}
\DeclareMathSymbol{\qG}{\mathord}{greekletters}{71}
\DeclareMathSymbol{\qD}{\mathord}{greekletters}{68}
\DeclareMathSymbol{\qE}{\mathord}{greekletters}{69}
\DeclareMathSymbol{\qZ}{\mathord}{greekletters}{90}
\DeclareMathSymbol{\qEt}{\mathord}{greekletters}{72}
\DeclareMathSymbol{\qTh}{\mathord}{greekletters}{74}
\DeclareMathSymbol{\qI}{\mathord}{greekletters}{73}
\DeclareMathSymbol{\qK}{\mathord}{greekletters}{75}
\DeclareMathSymbol{\qL}{\mathord}{greekletters}{76}
\DeclareMathSymbol{\qM}{\mathord}{greekletters}{77}
\DeclareMathSymbol{\qN}{\mathord}{greekletters}{78}
\DeclareMathSymbol{\qX}{\mathord}{greekletters}{88}
\DeclareMathSymbol{\qO}{\mathord}{greekletters}{79}
\DeclareMathSymbol{\qP}{\mathord}{greekletters}{80}
\DeclareMathSymbol{\qR}{\mathord}{greekletters}{82}
\DeclareMathSymbol{\qS}{\mathord}{greekletters}{83}
\DeclareMathSymbol{\qT}{\mathord}{greekletters}{84}
\DeclareMathSymbol{\qU}{\mathord}{greekletters}{85}
\DeclareMathSymbol{\qPh}{\mathord}{greekletters}{70}
\DeclareMathSymbol{\qCh}{\mathord}{greekletters}{81}
\DeclareMathSymbol{\qPs}{\mathord}{greekletters}{89}
\DeclareMathSymbol{\qOm}{\mathord}{greekletters}{87}
\DeclareMathSymbol{\qa}{\mathord}{greekletters}{97}
\DeclareMathSymbol{\qb}{\mathord}{greekletters}{98}
\DeclareMathSymbol{\qg}{\mathord}{greekletters}{103}
\DeclareMathSymbol{\qd}{\mathord}{greekletters}{100}
\DeclareMathSymbol{\qe}{\mathord}{greekletters}{101}
\DeclareMathSymbol{\qz}{\mathord}{greekletters}{122}
\DeclareMathSymbol{\qet}{\mathord}{greekletters}{104}
\DeclareMathSymbol{\qth}{\mathord}{greekletters}{106}
\DeclareMathSymbol{\qi}{\mathord}{greekletters}{105}
\DeclareMathSymbol{\qk}{\mathord}{greekletters}{107}
\DeclareMathSymbol{\ql}{\mathord}{greekletters}{108}
\DeclareMathSymbol{\qm}{\mathord}{greekletters}{109}
\DeclareMathSymbol{\qn}{\mathord}{greekletters}{110}
\DeclareMathSymbol{\qx}{\mathord}{greekletters}{120}
\DeclareMathSymbol{\qo}{\mathord}{greekletters}{111}
\DeclareMathSymbol{\qp}{\mathord}{greekletters}{112}
\DeclareMathSymbol{\qr}{\mathord}{greekletters}{114}
\DeclareMathSymbol{\fs}{\mathord}{greekletters}{99}       % ς final sigma
\DeclareMathSymbol{\qs}{\mathord}{greekletters}{115}       % σ (ς at end of word)
\DeclareMathSymbol{\qt}{\mathord}{greekletters}{116}
\DeclareMathSymbol{\qu}{\mathord}{greekletters}{117}
\DeclareMathSymbol{\qvf}{\mathord}{greekletters}{102}
\DeclareMathSymbol{\qch}{\mathord}{greekletters}{113}
\DeclareMathSymbol{\qps}{\mathord}{greekletters}{121}
\DeclareMathSymbol{\qom}{\mathord}{greekletters}{119}
\DeclareMathSymbol{\sui}{\mathord}{greekletters}{124}
\DeclareMathSymbol{\dig}{\mathord}{greekletters}{147}
\DeclareMathAccent{\uml}{\mathord}{greekletters}{34} % diairesis
\DeclareMathAccent{\umld}{\mathord}{greekletters}{35} % diairesis and acute accent
\DeclareMathAccent{\mcr}{\mathord}{greekletters}{31}
\DeclareMathAccent{\aca}{\mathord}{greekletters}{39} % acute accent
\DeclareMathAccent{\ga}{\mathord}{greekletters}{96} % grave accent
\DeclareMathAccent{\rb}{\mathord}{greekletters}{60} % rough breathing
\DeclareMathAccent{\smb}{\mathord}{greekletters}{62} % smooth breathing
\DeclareMathAccent{\ca}{\mathord}{greekletters}{126} % circonflex accent
\DeclareMathAccent{\carb}{\mathord}{greekletters}{64} %  circonflex accent and rough breathing
\DeclareMathAccent{\casb}{\mathord}{greekletters}{92} %  circonflex accent and smooth breathing
\DeclareMathAccent{\aarb}{\mathord}{greekletters}{86} %  acute accent and rough breathing
\DeclareMathAccent{\aasb}{\mathord}{greekletters}{94} %  acute accent and smooth breathing
\DeclareMathAccent{\garb}{\mathord}{greekletters}{67} %  grave accent and rough breathing
\DeclareMathAccent{\gasb}{\mathord}{greekletters}{95} %  grave accent and smooth breathing
\DeclareTextSymbol{\textquoteleft}{LGR}{28}      % virgolette: sinistra
\DeclareTextSymbol{\textquoteright}{LGR}{29}     % virgolette: destra

\definecolor{orcidlogocol}{rgb}{0.65, 0.807, 0.223}

\newcommand{\orcid}[1]{$\,$\href{https://orcid.org/#1}{\textcolor{orcidlogocol}{\faOrcid}}}

\title{
\textbf{Orbital and Spectroscopic Signatures of the MOND External Field Effect in Planetary and Binary Systems}
}

\author[]{
Lorenzo Iorio\,\orcid{0000-0003-4949-2694}
}

\affil[]{
\href{https://ror.org/01ehyh486}{Ministero dell'Istruzione e del Merito}
\\
Viale Unit\`{a} di Italia 68, I-70125, Bari, Italy \\ email: \href{mailto:lorenzo.iorio@libero.it}{\texttt{lorenzo.iorio@libero.it}}
}

\date{\today}
\providecommand{\keywords}[1]{keywords--- #1}

\begin{document}

\maketitle

\begin{center}
\section*{Abstract}
\end{center}
In non-relativistic Lagrangian formulations of Modified Newtonian Dynamics (MOND), the non-linearity of the modified Poisson equation violates the Strong Equivalence Principle via the External Field Effect (EFE). Inside the strong-field regime of a bound two-body system---where the internal gravitational acceleration $g$ greatly exceeds the critical scale $A_0 \simeq 1.2\times 10^{-10}\,\mathrm{m\,s^{-2}}$---the external Galactic gravitational field $g_\mathrm{ext}$ induces an anomalous quadrupolar tidal potential $\qD U_{Q_2^\mathrm{M}}$, aligned with the Galactic Center direction $\bds{\hat{s}}$ and parameterized by a quadrupole parameter $Q_2^\mathrm{M}$ sensitive to $g_\mathrm{ext}/A_0$. Here, we analytically derive the resulting long-term orbital precessions for arbitrary eccentricity $e$, inclination $I$, and orientation of $\bds{\hat{s}}$, finding good agreement between Saturn's perihelion bounds and recent Cassini data reductions. We then compute both the exact instantaneous and net per-orbit shifts in the radial-velocity semi-amplitude $K$---showing that an intra-orbital $2f$ harmonic modulation survives even in the edge-on limit ($I \to 90^\circ$) where the per-orbit average vanishes---together with the full radial-velocity curve perturbation and the secular drift $\ang{\dot{x}}$ of the projected semimajor axis in binary pulsar timing. Applying these formulas to exoplanets, spectroscopic binaries, and wide binary pulsars yields preliminary \emph{in situ} constraints on $\left\lvert Q_2^\mathrm{M}\right\rvert$ and establishes the observational requirements to map the EFE across the Galaxy.
\\
\\
\keywords{Modified Newtonian dynamics (1069) --- Non-standard theories of gravity (1118) --- Celestial mechanics (211) --- Ephemerides (464) --- Spectroscopic binary stars (1557) --- Exoplanets (498)}\\

\section{Introduction}\lb{Intro}
Modified Newtonian Dynamics (MOND), originally proposed by \citet{1983ApJ...270..365M} as an empirical alternative to dark matter to account for the flat rotation curves of spiral galaxies, postulates a breakdown of Newtonian gravity (or inertia) when the gravitational acceleration $g$ falls below a universal critical scale $A_0 \simeq 1.2\times 10^{-10}\,\mathrm{m\,s^{-2}}$. In non-relativistic Lagrangian formulations of MOND, such as the AQUAL theory of \citet{1984ApJ...286....7B} and the quasi-linear MOND (QUMOND) framework of \citet{2010MNRAS.403..886M}, the non-linearity of the modified Poisson equation gives rise to a fundamental violation of the Strong Equivalence Principle known as the External Field Effect (EFE). Because of the EFE, the internal dynamics of a self-gravitating system---such as the Solar System, a binary star, or a planetary system---is directly influenced by the external Galactic gravitational field $\bds{g}_\mathrm{ext}$ in which it is embedded, even if the external field is uniform.

Specifically, as first pointed out by \citet{2009MNRAS.399..474M} and subsequently investigated in detail by \citet{2011MNRAS.412.2530B} and \citet{2026PhRvD.114b4066P}, inside the strong-field regime ($g \gg A_0$) deep within a Keplerian system of primary mass $M$, the transition to the MONDian regime at large distances---beyond the MOND radius $r_\mathrm{M} := \sqrt{GM/A_0}$, where $G$ is the Newtonian gravitational constant---generates an anomalous, traceless quadrupolar tidal potential at position $\bds{r}$,
\eqi 
\qD U_{Q_2^\mathrm{M}} = -\rp{Q_2^\mathrm{M}}{6}\qua{3\ton{\bds{r}\bds\cdot\bds{\hat{s}}}^2 - r^2},\lb{Pot_M} 
\eqf
aligned with the unit vector $\bds{\hat{s}}$ pointing toward the Galactic Center. This quadrupolar perturbation is characterized by a single parameter $Q_2^\mathrm{M}$ (with dimensions of $\mathrm{s^{-2}}$), whose numerical value scales as $Q_2^\mathrm{M} \propto M^{-1/2}$ and depends on the specific MOND interpolating function as well as on the ratio $g_\mathrm{ext}/A_0$. 
In general, no universal closed-form analytical expression exists for $Q_2^\mathrm{M}$ valid for an arbitrary MOND interpolating function, because its exact evaluation requires solving the non-linear modified Poisson equation across the transition zone around $r \sim r_\mathrm{M}$, where the internal field $GM/r^2$ and the external Galactic field $g_\mathrm{ext}$ become comparable. Explicit analytical formulas can only be derived in specific limiting regimes or idealized models---such as the exact integral representation and weak-external-field ($g_\mathrm{ext} \ll A_0$) expansion in QUMOND obtained by \citet{2009MNRAS.399..474M}, or the closed-form expression derived by \citet{2011MNRAS.412.2530B} for a sharp Heaviside step interpolating function.
Consequently, treating $Q_2^\mathrm{M}$ as a free phenomenological parameter to be constrained directly by observations provides a model-independent test of the MOND External Field Effect. In particular, for the Solar System planets as well as for the nearby binary $\alpha$ Centauri AB ($d_\star \simeq 1.35\,\mathrm{pc}$), both systems have a total mass of order $1\text{--}2\,M_\odot$ and reside at the Sun's Galactocentric distance, where $g_\mathrm{ext} \simeq (1.8\text{--}2.3)\times 10^{-10}\,\mathrm{m\,s^{-2}} \sim 1.5\text{--}1.9\,A_0$; in this regime, numerical integrations of AQUAL and QUMOND for standard interpolating functions predict $Q_2^\mathrm{M} \sim (1\text{--}4)\times 10^{-26}\,\mathrm{s^{-2}}$ \citep{2011MNRAS.412.2530B,2026PhRvD.114b4066P}. By contrast, extrasolar planetary systems located at different Galactocentric distances experience different external gravitational fields $g_\mathrm{ext}$, making their spectroscopic observations a unique probe of $Q_2^\mathrm{M}$ outside the Solar neighborhood.

In light of the increasingly accurate observations becoming available for a wide variety of astronomical systems---including Solar System planets, exoplanets, and stellar binaries---it is timely to analytically derive exact expressions for the effects induced by the MOND quadrupolar potential in \rfr{Pot_M} on quantities directly linked to measured observables, thereby enabling direct comparisons with the latest experimental results. Specifically, for Solar System planets---where $r_\mathrm{M} \simeq 7030\,\mathrm{au}$---it is useful to compute the long-term orbital precessions caused by \rfr{Pot_M}. Conversely, for extrasolar planets and binary stars, where the direct observable is the radial velocity, it is essential to determine the perturbation induced by \rfr{Pot_M} on the radial-velocity semi-amplitude as well. 

These tasks are carried out in Sections \ref{sec_uno} and \ref{sec_due}, respectively, where we also examine the edge-on regime ($I \to 90^\circ$), partial orbital arcs, and the total perturbation on the radial-velocity curve. Section \ref{sec_pulsar} extends the analytical treatment to the projected semimajor axis drift in binary pulsar timing, Section \ref{sec_galactic} explores Galactic mapping and spectroscopic detectability prospects across different external-field regimes, and Section \ref{conclu} summarizes the findings and offers conclusions.
\section{The Orbital Precessions}\lb{sec_uno}
Let $\mathcal{S}$ be a restricted two-body system consisting of a massive primary of mass $M$ and a test particle orbiting it at a position $\bds r$. The aim of this section is to analytically calculate the long-term precessions induced by \rfr{Pot_M} on the orbit of the test particle.

By using the standard perturbative techniques encoded in the Lagrange planetary equations \citep{2011rcms.book.....K}---which rely on averaging the perturbing potential at hand, here given by \rfr{Pot_M}, over one orbital revolution and differentiating the resulting averaged potential with respect to the Keplerian orbital elements---the long-term orbital precessions turn out to be
\begin{align}
\ang{\dert a t} \lb{dadt} & = 0, \acap
\ang{\dert e t} \lb{dedt} & = \rp{5 eQ_2^\mathrm{M}\sqrt{1 - e^2}}{4 n_\mathrm{K}}\qua{-2 \mathtt{sl}\,\mathtt{sm} \cos 2\omega + \ton{\mathtt{sl}^2 - \mathtt{sm}^2} \sin 2\omega}, \acap
\ang{\dert I t} \lb{dIdt} & = \rp{Q_2^\mathrm{M}\mathtt{sh}}{4 n_\mathrm{K}\sqrt{1 - e^2}}\qua{\ton{2 + 3 e^2} \mathtt{sl} + 5 e^2 \ton{\mathtt{sl}\cos 2\omega + \mathtt{sm}\sin 2\omega}}, \acap
\ang{\dert{\mathit{\Omega}} t} \lb{dOdt} & = \rp{Q_2^\mathrm{M}\csc I \mathtt{sh}}{4 n_\mathrm{K}\sqrt{1 - e^2}}\grf{\ton{2 + 3 e^2} \mathtt{sm} +  5 e^2\ton{-\mathtt{sm}\cos 2\omega + \mathtt{sl}\sin 2\omega}}, \acap
\ang{\dert \omega t} \nonumber & = -\rp{Q_2^\mathrm{M}}{4 n_\mathrm{K}\sqrt{1 - e^2}}\grf{\ton{-1 + e^2} \qua{-2 + 3\ton{\mathtt{sl}^2 + \mathtt{sm}^2}} + \ton{2 + 3 e^2} \mathtt{sh}\,\mathtt{sm} \cot I  \right.\acap
\nonumber &\left. -5\qua{-\ton{-1 + e^2}\ton{\mathtt{sl}^2 - \mathtt{sm}^2} + e^2 \mathtt{sh}\,\mathtt{sm} \cot I} \cos 2\omega \right. \acap
\lb{dodt} &\left. + 5 \mathtt{sl} \qua{2 \mathtt{sm} \ton{-1 + e^2} + e^2 \mathtt{sh} \cot I} \sin 2\omega}, \acap
\ang{\dert \eta t} \nonumber & = -\rp{Q_2^\mathrm{M}}{12 n_\mathrm{K}}\grf{\ton{7 + 3 e^2} \qua{-2 + 3\ton{\mathtt{sl}^2 + \mathtt{sm}^2}} + 15 \ton{1 + e^2}\ton{\mathtt{sl}^2 - \mathtt{sm}^2}\cos 2\omega + \right.\acap
\lb{detadt} & \left. + 30 \ton{1 + e^2} \mathtt{sl}\,\mathtt{sm}\sin 2\omega}.
\end{align}
In \rfrs{dedt}{detadt}, $a$ is the semimajor axis of the test particle, $\nk:=\sqrt{\qm/a^3}$ is the Keplerian orbital frequency of its motion  around the primary whose standard gravitational parameter $\qm$ is defined as the product of the Newtonian constant of gravitation, $G$, and its mass $M$, while $e$, $I$, $\mathit{\Omega}$, $\omega$, and $\eta$ are the particle's eccentricity, inclination, longitude of the ascending node, argument of pericenter, and mean anomaly at epoch, respectively. 
Note that \rfrs{dOdt}{dodt} can be combined to yield the precession of the longitude of pericenter,  $\varpi:=\mathit{\Omega}+\omega$.
In \rfrs{dedt}{detadt}, we also have
\begin{align}
\mathtt{sl} \lb{Rl}& :={\bds{\hat{s}}}\bds\cdot\bds{\hat{l}}, \acap
\mathtt{sm} \lb{Rm}& :={\bds{\hat{s}}}\bds\cdot\bds{\hat{m}}, \acap
\mathtt{sh} \lb{Rh}& :={\bds{\hat{s}}}\bds\cdot\bds{\hat{h}},
\end{align}
where
\begin{align}
\bds{\hat{l}} \lb{elle} & = \grf{\cos\mathit{\Omega}, \sin\mathit{\Omega}, 0},\acap
\bds{\hat{m}} \lb{emme} & = \grf{-\cos I\sin\mathit{\Omega}, \cos I\cos\mathit{\Omega}, \sin I},\acap
\bds{\hat{h}} \lb{acca} & = \grf{\sin I\sin\mathit{\Omega}, -\sin I\cos\mathit{\Omega}, \cos I}.
\end{align}
While the particle's unit vector $\bds{\hat{l}}$ is directed along the line of nodes toward the ascending node $\ascnode$,  $\bds{\hat{h}}$ is aligned with the orbital angular momentum. Finally, $\bds{\hat{m}}$, lying in the orbital plane of the particle, is defined such that the relation $\bds{\hat{l}}\bds\times \bds{\hat{m}}= \bds{\hat{h}}$ always holds true. \Rfrs{dadt}{detadt} denote the particle's secular orbital rates averaged over one orbital revolution. 
%These expressions are valid for arbitrary orbital eccentricities and inclinations relative to the fundamental $xy$-plane of the adopted reference frame.

The Ephemerides of Planets and the Moon (EPM) \citep{2014CeMDA.119..237P}, developed by the Institute of Applied Astronomy of the Russian Academy of Sciences (IAA RAS), are oriented to the International Celestial Reference Frame (ICRF) \citep{2020A&A...644A.159C}, which serves as the practical realization of the International Celestial Reference System (ICRS)---a standard reference framework likewise adopted \citep{2023A&A...674A.169W} by the other major modern planetary ephemerides, namely the Jet Propulsion Laboratory (JPL) Development Ephemerides (DE) \citep{2021AJ....161..105P} and the Intégrateur Numérique Planétaire de l'Observatoire de Paris (INPOP) \citep{2008A&A...477..315F}. Within this barycentric, kinematically non-rotating coordinate system, the fundamental $xy$-plane corresponds to the mean celestial equator at the J2000.0 epoch, with the $x$-axis directed toward the J2000.0 dynamical vernal equinox (within the sub-arcsecond alignment tolerance of the FK5 system). Relative to the ICRS/ICRF, the angular coordinates of the Galactic Center---associated with the compact radio source Sagittarius A* (Sgr A*)---are approximately \citep{2023AJ....165...49G}
\eqi
\alpha_\mathrm{GC} \approx 266.4168^\circ\lb{RA}
\eqf 
in right ascension and 
\eqi
\delta_\mathrm{GC} \approx -29.0078^\circ\lb{dec}
\eqf 
in declination, corresponding to the unit direction cosines 
\begin{align}
\hat{s}_x \lb{ex} & \approx -0.054658,\acap
\hat{s}_y  \lb{ey} &\approx -0.872844,\acap
\hat{s}_z \lb{ez} &\approx  -0.484929.
\end{align} 
%(while the nominal origin of the IAU 1958 Galactic coordinate system, $l = 0^\circ, b = 0^\circ$, lies slightly offset at $\alpha \approx 266.4051^\circ$ and $\delta %\approx -28.9362^\circ$, with direction cosines $(-0.054874, -0.873437, -0.483835)$).
%

It is worth noting that \rfrs{dedt}{detadt} are  more general than the analytical expressions derived by \citet{2011MNRAS.412.2530B}. Indeed, \citet{2011MNRAS.412.2530B} formulated their planetary precessions in the ecliptic plane by assuming zero orbital inclinations ($I = 0$) and aligning the reference $x$-axis with the ecliptic projection of the Galactic Center direction. However, modern planetary ephemerides  operate in the BCRS/ICRF, whose fundamental $xy$-plane is the J2000.0 mean celestial equator---with respect to which all Solar System planets have sizable inclinations ($I \approx 22^\circ\text{--}29^\circ$)---and whose $x$-axis points toward the J2000.0 dynamical vernal equinox. By retaining exact expressions for arbitrary $e$, $I$, and spatial orientation of $\bds{\hat{s}}$, \rfrs{dedt}{detadt} allow for a rigorous computation of both $\langle d\Omega/dt \rangle$ and $\langle d\omega/dt \rangle$---and hence of $\langle d\varpi/dt \rangle$---directly in the reference frame of the ephemerides, while also remaining immediately applicable to highly inclined and eccentric systems.

In order to obtain a preliminary upper bound on $\left\lvert Q_2^\mathrm{M}\right\rvert$ from existing planetary perihelion precession data, we use the formal uncertainties derived by \citet{2019AJ....157..220I} on the basis of the EPM2017 ephemerides---whose dynamical models, it should be noted, neither include the MOND quadrupolar potential nor solve for $Q_{2}^{\mathrm{M}}$ among the estimated parameters. Despite these limitations, we will show that this analytical approach, when conservatively calibrated, is in very good agreement with recent dedicated analyses \citep{2026PhRvD.114b4066P} that estimate $Q_{2}^{\mathrm{M}}$ by explicitly modeling its effects on the motion of Solar System spacecraft and planets.

Substituting \rfrs{ex}{ez} into the sum of \rfrs{dOdt}{dodt}, evaluated for Saturn, yields 
\eqi 
\ang{\dert\varpi t} = Q_2^\mathrm{M} \times \ton{2.16\times 10^8\,\mathrm{s}}.\lb{paragone} 
\eqf 
Comparing \rfr{paragone} with the formal uncertainty of $0.067$ milliarcseconds per century $\ton{\mathrm{mas}\,\mathrm{cty}^{\mathrm{-1}}}$---corresponding to $1.03\times 10^{-19}$ radians per second $\ton{\mathrm{rad}\,\mathrm{s}^{\mathrm{-1}}}$---reported for the Kronian perihelion precession in Table 1 of \citet{2019AJ....157..220I}, based on the EPM2017 ephemerides \citep{2018AstL...44..554P}, one obtains the following preliminary upper bound on the MOND quadrupole parameter: 
\eqi 
\left\lvert Q_2^\mathrm{M}\right\rvert\lesssim 4.7\times 10^{-28}\,\mathrm{s^{-2}}.\lb{wohoo} 
\eqf 

Repeating the same calculation for Mars, using the formal uncertainty of $0.003$ mas cty$^{-1}$ in its perihelion rate from \citet{2019AJ....157..220I}, yields 
\eqi 
\left\lvert Q_2^\mathrm{M}\right\rvert\lesssim 7.2\times 10^{-28}\,\mathrm{s^{-2}}.\lb{wohoo2} 
\eqf 
From this, it follows that Mars is potentially capable of providing constraints comparable to those from Saturn.

A preliminary bound one order of magnitude weaker is returned by Mercury. Indeed, the formal uncertainty of $0.008\,\mathrm{mas\,cty^{-1}}$ in its perihelion precession reported in \citet{2019AJ....157..220I} yields 
\eqi 
\left\lvert Q_2^\mathrm{M}\right\rvert\lesssim 7.2\times 10^{-27}\,\mathrm{s^{-2}}.\lb{wohoo5} 
\eqf

At the opposite extreme, performing the same analysis for Uranus with the formal perihelion precession uncertainty quoted in \citet{2019AJ....157..220I} $\ton{47.998\,\mathrm{mas}\,\mathrm{cty}^{-1}}$ gives 
\eqi 
\left\lvert Q_2^\mathrm{M}\right\rvert\lesssim 1.8\times 10^{-25}\,\mathrm{s^{-2}}.\lb{wohoo3} 
\eqf
It is evident that, at present, given the limited accuracy with which its orbit can be reconstructed, the cerulean seventh planet of the Solar System is not competitive with Mercury, Mars, and, especially, Saturn.

Conservatively rescaling the formal uncertainties in \citet{2019AJ....157..220I} by a factor of about $5$ yields good agreement between \rfr{wohoo} and the result obtained by \citet{2026PhRvD.114b4066P}, who processed a multiyear radiotracking dataset of the Cassini spacecraft by explicitly modeling MOND and estimating 
\eqi 
Q_{2}^{\mathrm{M}}= \ton{1.6\pm 1.8}\times 10^{-27}\,\mathrm{s}^{-2}
\eqf 
as a solve-for least-squares parameter.
\section{The Radial Velocity Semiamplitude and Binaries Outside the Solar System}\lb{sec_due}
\subsection{The instantaneous and per-orbit shifts of $K$}\lb{subsec_K_shifts}
The radial-velocity semi-amplitude
\eqi
K = \frac{\nk a_1 \sin I}{\sqrt{1-e^2}} = \frac{\qm_\mathrm{c}\sin I}{\sqrt{\qm a\ton{1-e^2}}}\lb{Kappa}
\eqf
is one of the quantities directly measured in a wide variety of binary systems outside the Solar System, such as extrasolar planets and double stars. In \rfr{Kappa}, $\qm_\mathrm{c} := G m_\mathrm{c}$ is the standard gravitational parameter of the unseen or fainter companion of mass $m_\mathrm{c}$, $\qm := G\ton{M + m_\mathrm{c}}$ is the total standard gravitational parameter of the system, $a_1 = \ton{\qm_\mathrm{c}/\qm}a$ is the semimajor axis of the barycentric orbit of the observed primary of mass $M$, and $I$ is the orbital inclination with respect to the plane of the sky. Since observational datasets for many such long-period systems now span one or more complete orbital revolutions of period $P_\mathrm{b}$, it is useful to analytically compute the net orbital shift $\ang{\Delta K}$ induced by the MOND quadrupolar potential in \rfr{Pot_M}.

Differentiating \rfr{Kappa} with respect to time through the osculating Keplerian orbital elements $a$, $e$, and $I$ yields the instantaneous rate of change of the radial-velocity semi-amplitude:
\eqi
\dert{K}{t} = K\qua{-\rp{1}{2a}\dert{a}{t} + \rp{e}{\ume}\dert{e}{t} + \cot I\,\dert{I}{t}}.\lb{dKdt_gen}
\eqf
Following the standard Gauss perturbative formalism \citep{2011rcms.book.....K}, the instantaneous rates of change of $a$, $e$, and $I$ are expressed in terms of the radial ($A_r$), transverse ($A_t$), and normal ($A_n$) components of a generic perturbing acceleration $\bds{A}$ along the co-rotating orthonormal triad $\grf{\bds{\hat{r}}, \bds{\hat{t}}, \bds{\hat{n}}}$ as
\begin{align}
\dert{a}{t} \lb{Gauss_a} & = \rp{2}{\nk\sqe}\ton{e\sin f\, A_r + \rp{p}{r}A_t}, \acap
\dert{e}{t} \lb{Gauss_e} & = \rp{\sqe}{\nk a}\qua{\sin f\, A_r + \ton{\cos f + \cos E}A_t}, \acap
\dert{I}{t} \lb{Gauss_I} & = \rp{r\cos u}{\nk a^2\sqe}A_n,
\end{align}
where $p := a\ton{\ume}$ is the semilatus rectum, $r = p/\ton{1 + e\cf}$ is the instantaneous orbital separation, $E$ is the eccentric anomaly, and $u := \omega + f$ is the argument of latitude. Substituting \rfrs{Gauss_a}{Gauss_I} into \rfr{dKdt_gen}, the radial terms proportional to $A_r$ cancel out identically. By further exploiting the Keplerian relations $p/r = 1 + e\cf$ and $\cos E = \ton{e + \cf}/\ton{1 + e\cf}$, which imply $e\ton{\cf + \cos E} - p/r = e\cos E - 1 = -r/a$, \rfr{dKdt_gen} simplifies to
\eqi
\dert{K}{t} = \rp{K r}{\nk a^2\sqe}\ton{-A_t + \cu\cot I\,A_n}.\lb{dKdt_simp}
\eqf

Adopting the standard celestial mechanics sign convention in which $\qD U_{Q_2^\mathrm{M}}$ denotes the perturbing force function (so that the perturbing acceleration is given by $\bds{A}_{Q_2^\mathrm{M}} = +\nabla\qD U_{Q_2^\mathrm{M}}$), \rfr{Pot_M} yields
\eqi
\bds{A}_{Q_2^\mathrm{M}} = -Q_2^\mathrm{M}r\qua{\ton{\bds{\hat{r}}\bds\cdot\bds{\hat{s}}}\bds{\hat{s}} - \rp{1}{3}\bds{\hat{r}}}.\lb{Acc_M}
\eqf
Expressing the co-rotating unit vectors in terms of the nodal triad defined in \rfrs{elle}{acca} via $\bds{\hat{r}} = \cu\,\bds{\hat{l}} + \su\,\bds{\hat{m}}$, $\bds{\hat{t}} = -\su\,\bds{\hat{l}} + \cu\,\bds{\hat{m}}$, and $\bds{\hat{n}} = \bds{\hat{h}}$, and using the projections of \rfrs{Rl}{Rh}, the transverse and normal components of \rfr{Acc_M} are
\begin{align}
A_t \lb{At_M} & = -Q_2^\mathrm{M}r\ton{\mathtt{sl}\cu + \mathtt{sm}\su}\ton{-\mathtt{sl}\su + \mathtt{sm}\cu}, \acap
A_n \lb{An_M} & = -Q_2^\mathrm{M}r\ton{\mathtt{sl}\cu + \mathtt{sm}\su}\mathtt{sh}.
\end{align}
Inserting \rfrs{At_M}{An_M} into \rfr{dKdt_simp} gives the exact instantaneous variation of $K$ as a function of the true anomaly $f$:
\eqi
\dert{K}{t} = \rp{K Q_2^\mathrm{M}\ton{\ume}^{3/2}}{\nk\ton{1 + e\cf}^2}\ton{\mathtt{sl}\cu + \mathtt{sm}\su}\qua{-\mathtt{sl}\su + \ton{\mathtt{sm} - \mathtt{sh}\cot I}\cu}.\lb{dKdt_M}
\eqf

To obtain the finite shift $\qD K\ton{f; f_0}$ accumulated between an initial reference true anomaly $f_0$ and a generic true anomaly $f$ to first order in $Q_2^\mathrm{M}$, we integrate \rfr{dKdt_M} by changing the integration variable from $t$ to $f$ via the Keplerian relation
\eqi
dt = \rp{\ton{\ume}^{3/2}}{\nk\ton{1 + e\cf}^2}\,df.\lb{dtdf}
\eqf
Notice that the eccentricity-dependent prefactor $\ton{\ume}^{3/2}/\ton{1 + e\cf}^2$ cancels out completely, yielding
\begin{align}
\qD K\ton{f; f_0} \nonumber & = \int_{f_0}^{f} \dert{K}{t}\dert{t}{f'}\,df' \acap
\nonumber & = \rp{K Q_2^\mathrm{M}}{4\nk^2}\grf{-2\,\mathtt{sl}\,\mathtt{sh}\cot I\ton{f - f_0} + \mathtt{sl}\ton{2\,\mathtt{sm} - \mathtt{sh}\cot I}\qua{\sin 2\ton{\omega + f} - \sin 2\ton{\omega + f_0}} \right. \acap
\lb{DeltaK_inst} & \left. + \ton{\mathtt{sl}^2 - \mathtt{sm}^2 + \mathtt{sm}\,\mathtt{sh}\cot I}\qua{\cos 2\ton{\omega + f} - \cos 2\ton{\omega + f_0}}}.
\end{align}
Remarkably, when parameterized in terms of the true anomaly, \rfr{DeltaK_inst} exhibits no explicit dependence on the orbital eccentricity $e$, which enters only implicitly through the temporal evolution $f\ton{t}$. Furthermore, evaluating \rfr{DeltaK_inst} over one full orbital revolution ($f = f_0 + 2\qp$) causes all harmonic terms to vanish identically, leaving the exact net per-orbit shift
\eqi
\ang{\qD K} = -\rp{\qp K Q_2^\mathrm{M}}{\nk^2}\,\mathtt{sl}\,\mathtt{sh}\cot I = -\rp{K Q_2^\mathrm{M} P_\mathrm{b}^2}{4\qp}\,\mathtt{sl}\,\mathtt{sh}\cot I.\lb{DeltaK_orb}
\eqf

As a concrete application of \rfr{DeltaK_orb} outside the Solar System, let us consider the nearby visual and spectroscopic binary system $\alpha$ Centauri AB, whose proximity to the Sun ($d_\star \simeq 1.35\,\mathrm{pc}$) also ensures that the local Galactic external field---and hence the expected value of $Q_2^\mathrm{M}$---is virtually identical to that in the Solar System. In the standard right-handed tangent-plane reference frame centered on the system---with the $x$-axis pointing toward celestial North, the $y$-axis toward celestial East, and the $z$-axis along the line of sight toward the observer---the unit direction cosines of the Galactic Center ($\alpha_\mathrm{GC} \approx 266.4168^\circ$, $\delta_\mathrm{GC} \approx -29.0078^\circ$) as seen from $\alpha$ Centauri ($\alpha_\star \approx 219.9021^\circ$, $\delta_\star \approx -60.8340^\circ$) are
\begin{align}
\hat{s}_x &\approx +0.289241,\lb{exaCen} \\
\hat{s}_y &\approx +0.634609,\lb{eyaCen} \\
\hat{s}_z &\approx -0.716666.\lb{ezaCen}
\end{align}
Adopting the well-determined orbital parameters of $\alpha$ Centauri AB from combined astrometric and radial-velocity solutions \citep{2016A&A...586A..90P,2021AJ....162...14A}---namely $P_\mathrm{b} = 79.91\,\mathrm{yr}$, $e = 0.5179$, $I = 79.23^\circ$, $\Omega = 204.85^\circ$, $\omega = 231.65^\circ$, and $K_1 \simeq 4.63\,\mathrm{km\,s^{-1}}$ for the primary---and substituting \rfrs{exaCen}{ezaCen} into \rfr{DeltaK_orb} yields
\eqi
\ang{\Delta K_1} = Q_2^\mathrm{M} \times \ton{7.37\times 10^{19}\,\mathrm{m\,s}}.\lb{DeltaKaCen}
\eqf
Comparing \rfr{DeltaKaCen} with a conservative formal uncertainty of \citep{2016A&A...586A..90P,2016A&A...594A.107K,2018AJ....155...24Z,2021AJ....162...14A} $\sigma_{K_1} \simeq 15\,\mathrm{m\,s^{-1}}$ (which accounts for zero-point offsets between historical and modern spectrographs; internal precisions of modern datasets reach $\sim 5\,\mathrm{m\,s^{-1}}$) returns the order-of-magnitude\footnote{It should be noted that the quoted uncertainty $\sigma _{K_{1}}$ stems from a purely Keplerian orbital fit in which $K_{1}$ is treated as a constant parameter and the MOND quadrupolar perturbation is not explicitly modeled. Accordingly, comparing the net per-orbit shift $\langle\Delta K_1\rangle$ directly against $\sigma _{K_{1}}$ yields a preliminary, order-of-magnitude upper bound; a more rigorous constraint would require re-analyzing the radial-velocity datasets across multi-orbit baselines while solving simultaneously for a secular drift $\dot {K}_{1}$ (or for $Q_{2}^{\mathrm{M}}$ directly).} preliminary upper bound
\eqi
\left\lvert Q_2^\mathrm{M}\right\rvert\lesssim 2.0\times 10^{-19}\,\mathrm{s^{-2}}\lb{boundaCen}
\eqf
(or $\left\lvert Q_2^\mathrm{M}\right\rvert\lesssim 6.8\times 10^{-20}\,\mathrm{s^{-2}}$ for $\sigma_{K_1} \simeq 5\,\mathrm{m\,s^{-1}}$).

Significantly weaker constraints are obtained when applying the same method to extrasolar planets. Because planetary companions induce radial-velocity semi-amplitudes $K$ orders of magnitude smaller than those of stellar binaries (typically tens of $\mathrm{m\,s^{-1}}$ rather than $\mathrm{km\,s^{-1}}$), their fractional uncertainties $\sigma_K/K$ are considerably larger, while the baseline of high-precision Doppler surveys restricts fully covered orbits to shorter periods. For instance, evaluating \rfr{DeltaK_orb} for the long-period giant planet 55 Cancri d \citep{2026ApJ..1009L...6X} ($P_\mathrm{b} \simeq 13.9\,\mathrm{yr}$, $e \simeq 0.015$, $I \simeq 93.9^\circ$, $K = 40.71 \pm 0.56\,\mathrm{m\,s^{-1}}$) yields a bound of only $\left\lvert Q_2^\mathrm{M}\right\rvert\lesssim 1.1\times 10^{-16}\,\mathrm{s^{-2}}$, whereas even extreme wide-orbit eccentric planets such as HR 5183 b \citep{2022MNRAS.516.3431V} ($P_\mathrm{b} \sim 102\,\mathrm{yr}$, $e \simeq 0.87$, $I \simeq 89.9^{+13.3}_{-13.5}{}^\circ$) cannot improve upon $\left\lvert Q_2^\mathrm{M}\right\rvert\lesssim 10^{-18}\,\mathrm{s^{-2}}$ even within the $1\sigma$ uncertainty range of its orbital inclination.

Although the upper bounds on $\left\lvert Q_2^\mathrm{M}\right\rvert$ inferred from extrasolar systems are several orders of magnitude weaker than those obtained within the Solar System, they retain a distinct physical value. First, while $Q_2^\mathrm{M}$ scales only weakly with the system's mass ($Q_2^\mathrm{M} \propto M^{-1/2}$), it depends much more sensitively on the local Galactic external field $g_\mathrm{ext}$---and thus on the system's Galactocentric position---as well as on the functional form of the MOND interpolating function. Whereas Solar System ephemerides and spacecraft radiotracking probe $Q_2^\mathrm{M}$ at a single location in the Milky Way, spectroscopic binaries and exoplanets offer the only currently available means to directly constrain the MOND quadrupolar parameter \emph{in situ} across different Galactic environments. Furthermore, for very nearby binaries such as $\alpha$ Centauri AB ($d_\star \simeq 1.35\,\mathrm{pc}$), which experience virtually the same $g_\mathrm{ext}$ as the Solar System, the bound in \rfr{boundaCen} provides a clean, independent check free from Solar System modeling systematics (such as asteroid perturbations or solar wind effects).
\subsection{Edge-on orbits and partial orbital arcs}\lb{subsec_edgeon_arcs}
A notable geometric feature of the net per-orbit shift in \rfr{DeltaK_orb} is its proportionality to $\cot I$. Consequently, for systems viewed nearly edge-on ($I \to 90^\circ$)---a configuration typical of transiting exoplanets and eclipsing binaries, as well as wide-orbit companions such as HR 5183 b---the secular per-orbit drift $\ang{\qD K}$ vanishes identically. However, inspecting the exact instantaneous expression in \rfr{DeltaK_inst} reveals that setting $I = 90^\circ$ ($\cot I = 0$) eliminates only the linear term proportional to $\ton{f - f_0}$, while leaving a non-vanishing, purely harmonic intra-orbital modulation at twice the orbital frequency:
\begin{align}
\left.\qD K\ton{f; f_0}\right\vert_{I=90^\circ} \nonumber &= \rp{K Q_2^\mathrm{M}}{4\nk^2}\grf{2\,\mathtt{sl}\,\mathtt{sm}\qua{\sin 2\ton{\omega + f} - \sin 2\ton{\omega + f_0}} + \right.\acap
\lb{DeltaK_edgeon}&\left. \ton{\mathtt{sl}^2 - \mathtt{sm}^2}\qua{\cos 2\ton{\omega + f} - \cos 2\ton{\omega + f_0}}}.
\end{align}
Thus, even when the full-orbit average $\ang{\qD K}$ vanishes due to an edge-on orientation, high-precision spectroscopic monitoring over fractions of an orbit can still probe $Q_2^\mathrm{M}$ through the $2f$ harmonic signature in \rfr{DeltaK_edgeon}. For instance, in the case of HR 5183 b ($P_\mathrm{b} \sim 102\,\mathrm{yr}$, $I \simeq 89.9^\circ$), the prefactor $K Q_2^\mathrm{M}/(4\nk^2)$ is unaffected by the $\cot I$ suppression, yielding an intra-orbital peak-to-peak amplitude of $\sim 10^{18}\,Q_2^\mathrm{M}\,\mathrm{m\,s}$ across periastron passage---comparable to the $1\sigma$-inclination per-orbit estimate discussed above, without requiring a departure from $I = 90^\circ$.

\begin{figure}[htbp]
\centering
\begin{tikzpicture}
\begin{axis}[
    width=0.82\textwidth,
    height=0.46\textwidth,
    xlabel={Orbital phase $\Delta f = f - f_0\ \mathrm{(rad)}$},
    ylabel={$\Delta K(f; f_0)\,/\,\left[K Q_2^\mathrm{M}/(4n_\mathrm{K}^2)\right]$},
    xmin=0, xmax=6.2832,
    xtick={0, 1.5708, 3.1416, 4.7124, 6.2832},
    xticklabels={$0$, $\pi/2$, $\pi$, $3\pi/2$, $2\pi$},
    grid=major,
    grid style={dashed, gray!30},
    legend pos=south west,
    legend style={font=\small, fill=white, fill opacity=0.85, draw=gray!50},
    every axis plot/.append style={thick}
]
% Illustrative orientation: sl = 0.5, sm = 0.5, sh = 1/sqrt(2) ~ 0.7071, omega = 0, f0 = 0
% Prefactor terms:
% A(I) = -2 * sl * sh * cot(I) = -0.707107 * cot(I)
% B(I) = sl * (2*sm - sh*cot(I)) = 0.5 - 0.353553 * cot(I)
% C(I) = sl^2 - sm^2 + sm*sh*cot(I) = 0.353553 * cot(I)

% Case 1: I = 30 deg (cot(30) = 1.73205) -> A = -1.2247, B = -0.1124, C = 0.6124
\addplot[blue, solid, domain=0:6.2832, samples=200] 
    {-1.22474*x - 0.11237*sin(deg(2*x)) + 0.61237*(cos(deg(2*x)) - 1)};
\addlegendentry{$I = 30^\circ$ (secular + harmonic)}

% Case 2: I = 60 deg (cot(60) = 0.57735) -> A = -0.4082, B = 0.2959, C = 0.2041
\addplot[red, dashed, domain=0:6.2832, samples=200] 
    {-0.40825*x + 0.29588*sin(deg(2*x)) + 0.20412*(cos(deg(2*x)) - 1)};
\addlegendentry{$I = 60^\circ$ (secular + harmonic)}

% Case 3: I = 90 deg (cot(90) = 0) -> A = 0, B = 0.5, C = 0
\addplot[black, dotted, very thick, domain=0:6.2832, samples=200] 
    {0.5*sin(deg(2*x))};
\addlegendentry{$I = 90^\circ$ (edge-on, pure $2f$ harmonic)}

\end{axis}
\end{tikzpicture}
\caption{Normalized instantaneous shift $\Delta K(f; f_0)/\left[K Q_2^\mathrm{M}/(4 n_\mathrm{K}^2)\right]$ from \rfr{DeltaK_inst} as a function of the swept true anomaly $\Delta f = f - f_0$ over one orbital revolution, for a representative orientation ($\mathtt{sl} = \mathtt{sm} = 1/2$, $\mathtt{sh} = 1/\sqrt{2}$, $\omega = 0$, $f_0 = 0$) and three orbital inclinations: $I = 30^\circ$ (solid blue), $I = 60^\circ$ (dashed red), and the edge-on limit $I = 90^\circ$ (dotted black) given by \rfr{DeltaK_edgeon}.}
\label{fig:DeltaK_inst}
\end{figure}
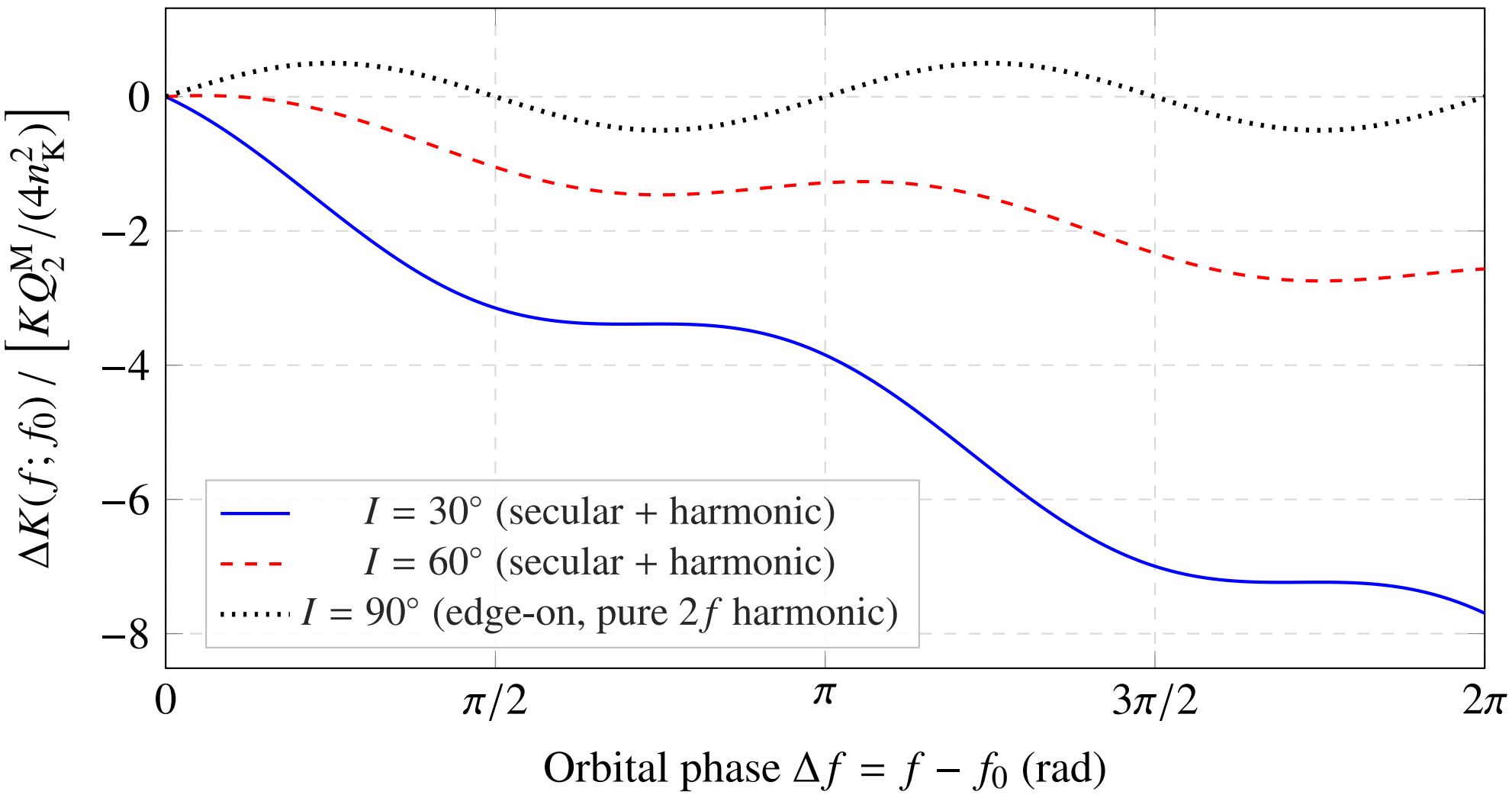

More generally, \rfr{DeltaK_inst} makes it possible to extend MOND EFE tests to long-period visual and spectroscopic binaries ($P_\mathrm{b} \sim 10^2\text{--}10^3\,\mathrm{yr}$) whose orbital periods exceed the baseline of existing Doppler surveys ($\qD f := f - f_0 < 2\qp$). Because the overall prefactor in \rfr{DeltaK_inst} scales as $K/\nk^2 \propto P_\mathrm{b}^2 \propto a^3$ (or $K P_\mathrm{b}^2 \propto a^{5/2}$ for fixed component masses), wider systems experience a strongly enhanced quadrupolar perturbation even over partial orbital arcs. Figure~\ref{fig:DeltaK_inst} illustrates the normalized intra-orbital evolution of $\qD K\ton{f; f_0}$ across a full revolution ($f - f_0 \in \qua{0, 2\qp}$) for different orbital inclinations, highlighting the transition from a combined secular-plus-harmonic drift at intermediate inclinations to a pure $2f$ oscillation at $I = 90^\circ$.

\subsection{Total perturbation of the radial-velocity curve}\lb{subsec_RV_curve}
In actual spectroscopic observations, the semi-amplitude $K$ is not measured in isolation, but rather inferred jointly with the other orbital elements from the time series of the barycentric radial velocity of the observed star,
\eqi
V_\mathrm{rad} = \gamma + K\qua{\cos\ton{\omega + f} + e\cos\omega},\lb{Vrad_Kep}
\eqf
where $\gamma$ is the systemic radial velocity of the binary barycenter. To first order in the MOND quadrupole parameter $Q_2^\mathrm{M}$, the total instantaneous perturbation $\qD V_\mathrm{rad}\ton{f; f_0}$ accumulated relative to a reference epoch $t_0$ (corresponding to true anomaly $f_0$) arises from the simultaneous variation of all osculating Keplerian elements entering \rfr{Vrad_Kep}:
\begin{align}
\qD V_\mathrm{rad}\ton{f; f_0} \nonumber & = \qD K\qua{\cos\ton{\omega + f} + e\cos\omega} + K\cos\omega\,\qD e - K\qua{\sin\ton{\omega + f} + e\sin\omega}\qD\omega \acap
\lb{DeltaV_gen} & \quad - K\sin\ton{\omega + f}\qD f,
\end{align}
where $\qD K\ton{f; f_0}$ is given by \rfr{DeltaK_inst}, while $\qD e\ton{f; f_0}$, $\qD\omega\ton{f; f_0}$, and $\qD f\ton{f; f_0}$ denote the instantaneous first-order shifts in the eccentricity, argument of pericenter, and true anomaly at fixed observation time $t$, respectively. Note that $\qD\gamma = 0$ because the uniform external Galactic field $\bds{g}_\mathrm{ext}$ induces no internal relative acceleration on the binary center of mass beyond the standard Galactic potential.

Following the Gauss perturbative formalism \citep{2011rcms.book.....K}, the instantaneous rate of  $\omega$ reads
\eqi
\dert{\omega}{t}  = \rp{\sqe}{\nk a e}\qua{-\cos f\,A_r + \ton{1 + \rp{r}{p}}\sin f\,A_t} - \cos I\,\dert{\mathit{\Omega}}{t},\lb{dodt_gauss}
\eqf
where 
\eqi
\dert{\mathit{\Omega}}{t} = \frac{r\su\csc I\,A_n}{\nk a^2\sqe}.\lb{dOdt_gauss}
\eqf 
Substituting the radial component of \rfr{Acc_M},
\eqi
A_r = -Q_2^\mathrm{M}r\qua{\ton{\mathtt{sl}\cu + \mathtt{sm}\su}^2 - \rp{1}{3}},\lb{Ar_M}
\eqf
together with \rfrs{At_M}{An_M} into \rfr{Gauss_e} and \rfrs{dodt_gauss}{dOdt_gauss} and integrating with respect to $f$ via \rfr{dtdf} yields the exact finite shifts $\qD e\ton{f; f_0}$ and $\qD\omega\ton{f; f_0}$:
\begin{align}
\qD e\ton{f; f_0} \lb{Deltae_inst} & = \rp{Q_2^\mathrm{M}\ton{\ume}^2}{\nk^2}\int_{f_0}^{f} \rp{1}{\ton{1 + e\cos f'}^3}\qua{\sin f'\,\tilde{A}_r\ton{f'} + \rp{e + 2\cos f' + e\cos^2 f'}{1 + e\cos f'}\tilde{A}_t\ton{f'}}df', \acap
\qD\omega\ton{f; f_0} \nonumber & = \rp{Q_2^\mathrm{M}\ton{\ume}^2}{\nk^2 e}\int_{f_0}^{f} \rp{1}{\ton{1 + e\cos f'}^3}\qua{-\cos f'\,\tilde{A}_r\ton{f'} + \rp{\ton{2 + e\cos f'}\sin f'}{1 + e\cos f'}\tilde{A}_t\ton{f'}}df' - \acap
\lb{Deltao_inst} & \cos I\,\qD\mathit{\Omega}\ton{f; f_0},
\end{align}
where we introduced the dimensionless directional functions $\tilde{A}_r\ton{f} := -\qua{\ton{\mathtt{sl}\cu + \mathtt{sm}\su}^2 - 1/3}$ and $\tilde{A}_t\ton{f} := -\ton{\mathtt{sl}\cu + \mathtt{sm}\su}\ton{-\mathtt{sl}\su + \mathtt{sm}\cu}$. Similarly, the perturbation in the true anomaly at fixed time $t$ follows from differentiating the Keplerian relation between $f$ and the mean anomaly $\mathcal{M} = \mathcal{M}_0 + \nk\ton{t - t_0}$,
\eqi
\qD f\ton{f; f_0} = \rp{\ton{1 + e\cf}^2}{\ton{\ume}^{3/2}}\qD\mathcal{M}\ton{f; f_0} + \rp{\ton{2 + e\cf}\sf}{\ume}\qD e\ton{f; f_0},\lb{Deltaf_inst}
\eqf
where $\qD\mathcal{M}\ton{f; f_0}$ combines the shift in the mean anomaly at epoch $\qD\eta\ton{f; f_0}$ with the accumulated mean-motion drift $\int_{t_0}^{t}\qD\nk\,dt' = -\rp{3}{2}\nk\int_{t_0}^{t}\ton{\qD a/a}\,dt'$.

Inserting \rfr{DeltaK_inst} and \rfrs{Deltae_inst}{Deltaf_inst} into \rfr{DeltaV_gen} reveals two key properties of the spectroscopic signal:
\begin{enumerate}
    \item \emph{Invariance under rotations around the line of sight:} In \rfr{DeltaV_gen}, the nodal term $-\cos I\,\qD\mathit{\Omega}$ inside $\qD\omega$ does not cancel against $\qD K$, because $\qD K$ already incorporates $\cot I\,\qD I$ while leaving $\mathit{\Omega}$ free. However, because $\mathit{\Omega}$ only rotates the orbit in the plane of the sky, $\qD\mathit{\Omega}$ enters $\qD V_\mathrm{rad}$ solely through the geometric redefinition of the periastron longitude $\varpi = \mathit{\Omega} + \omega$ projected onto the sky plane, ensuring that the physical radial velocity remains strictly invariant under rigid rotations about the line of sight.
    \item \emph{Distinctive spectral and secular signature:} Whereas a purely Keplerian radial-velocity curve contains only the fundamental orbital frequency ($f$) and a constant offset, \rfr{DeltaV_gen} generates both higher-order harmonics (at frequencies $2f$ and $3f$, arising from products such as $\cos 2\ton{\omega + f}\cos\ton{\omega + f}$) and non-periodic secular terms proportional to $\ton{f - f_0}\cos\ton{\omega + f}$ (from the linear drift in $\qD K$) and $\ton{t - t_0}\sin\ton{\omega + f}$ (from the pericenter precession $\ang{\dot{\omega}}$ and mean-motion shift).
\end{enumerate}
Over multi-orbit baselines, the secular terms in $\qD V_\mathrm{rad}$ grow linearly with time, producing an unambiguous phase-modulated drift in the radial-velocity residuals that cannot be absorbed into a static Keplerian parameter fit.
\section{Application to Binary Pulsar Timing}\lb{sec_pulsar}
A closely related observable to the radial-velocity semi-amplitude $K$ is the projected semimajor axis of the pulsar orbit,
\eqi
x := \rp{a_1\sin I}{c} = \rp{\qm_\mathrm{c}}{\qm c}a\sin I,\lb{x_proj}
\eqf
which is measured in light-seconds ($\mathrm{lt\text{-}s}$) to extraordinary precision via pulse time-of-arrival (TOA) analysis in binary pulsars. Differentiating \rfr{x_proj} with respect to time through the osculating Keplerian elements $a$ and $I$ yields
\eqi
\dert{x}{t} = x\ton{\rp{1}{a}\dert{a}{t} + \cot I\,\dert{I}{t}}.\lb{dxdt_gen}
\eqf
Substituting \rfr{Gauss_a} and \rfr{Gauss_I} into \rfr{dxdt_gen} gives the instantaneous rate of change in terms of the perturbing acceleration components:
\eqi
\dert{x}{t} = \rp{x}{\nk a\sqe}\qua{2e\sin f\,A_r + \rp{2p}{r}A_t + \rp{r}{a}\cos u\cot I\,A_n}.\lb{dxdt_Gauss}
\eqf
For the MOND quadrupolar acceleration in \rfr{Acc_M}, inserting \rfr{Ar_M} and \rfrs{At_M}{An_M} into \rfr{dxdt_Gauss} and integrating over one complete orbital revolution via \rfr{dtdf} causes the radial and transverse contributions to vanish identically (in agreement with $\ang{da/dt} = 0$ in \rfr{dadt}), leaving a purely inclination-driven secular drift
\begin{align}
\ang{\dot{x}} \nonumber & = x\cot I\ang{\dert{I}{t}} \acap
\lb{xdot_M} & = \rp{Q_2^\mathrm{M} x\cot I\,\mathtt{sh}}{4\nk\sqe}\qua{\ton{2 + 3e^2}\mathtt{sl} + 5e^2\ton{\mathtt{sl}\cos 2\omega + \mathtt{sm}\sin 2\omega}},
\end{align}
where we used \rfr{dIdt}. Unlike the net per-orbit shift $\ang{\qD K}$ in \rfr{DeltaK_orb}---in which the secular eccentricity variation cancels the explicit $e$- and $\omega$-dependent terms of $\ang{dI/dt}$---the projected semimajor axis rate $\ang{\dot{x}}$ retains the full eccentricity and periastron-argument dependence of the orbital-plane precession.

Because $\ang{\dot{x}} \propto x/\nk \propto P_\mathrm{b}^{5/3}$, wide binary pulsars with long orbital periods provide the highest sensitivity to $Q_2^\mathrm{M}$. As an illustrative example, consider the eccentric binary pulsar PSR B1259$-$63 ($P_\mathrm{b} \simeq 3.39\,\mathrm{yr}$, $\nk \simeq 5.88\times 10^{-8}\,\mathrm{s^{-1}}$, $e \simeq 0.870$, $x \simeq 1296.3\,\mathrm{lt\text{-}s}$, $\omega \simeq 138.7^\circ$, $I \simeq 154^\circ$; \citealt{2014MNRAS.437.3255S,2018MNRAS.479.4849M}), located at a distance of $\simeq 2.6\,\mathrm{kpc}$ in the Galactic plane. Evaluating the prefactor in \rfr{xdot_M} yields $x/\ton{4\nk\sqe} \simeq 1.12\times 10^{10}\,\mathrm{lt\text{-}s^2}$; taking into account the geometric projection factors (of order unity), comparing \rfr{xdot_M} with typical timing uncertainties $\sigma_{\dot{x}} \sim 10^{-11}\text{--}10^{-10}\,\mathrm{s\,s^{-1}}$ for this system (which are limited by rotational timing noise and circumstellar disk interactions with its Be-star companion) implies a preliminary bound $\left\lvert Q_2^\mathrm{M}\right\rvert \lesssim 10^{-20}\,\mathrm{s^{-2}}$---comparable to that from $\alpha$ Centauri AB, but achieved over an orbital period more than twenty times shorter. Even tighter constraints, down to $\left\lvert Q_2^\mathrm{M}\right\rvert \lesssim 10^{-23}\text{--}10^{-22}\,\mathrm{s^{-2}}$, are achievable in wide binary pulsars with clean compact companions (such as white dwarfs or neutron stars) on multi-year orbits ($P_\mathrm{b} \sim 1\text{--}10\,\mathrm{yr}$, $x \sim 10^2\text{--}10^3\,\mathrm{lt\text{-}s}$), where the absence of stellar winds allows $\dot{x}$ to be measured to $\sigma_{\dot{x}} \sim 10^{-14}\text{--}10^{-13}\,\mathrm{s\,s^{-1}}$.
\section{Galactic Mapping and Detectability Prospects}\lb{sec_galactic}
A central motivation for extending MOND EFE tests beyond the Solar System is that the quadrupole parameter $Q_2^\mathrm{M}$ acts as a sensitive local probe of the external Galactic gravitational field $g_\mathrm{ext}$ and of the functional form of the MOND interpolating function $\mu\ton{g/A_0}$ \citep{2009MNRAS.399..474M,2011MNRAS.412.2530B}. Dimensionally, $Q_2^\mathrm{M}$ can be written as
\eqi
Q_2^\mathrm{M} = \sqrt{\rp{A_0^3}{GM}}\,q\!\ton{\rp{g_\mathrm{ext}}{A_0}},\lb{Q2_scaling}
\eqf
where $\sqrt{A_0^3/(GM)} \simeq 3.6\times 10^{-25}\,\mathrm{s^{-2}}\,\ton{M/M_\odot}^{-1/2}$ sets the characteristic inverse-square-time scale at the MOND radius $r_\mathrm{M}$, while the dimensionless form factor $q\ton{g_\mathrm{ext}/A_0}$ encodes the non-linear transition across $r \sim r_\mathrm{M}$. Depending on the Galactocentric distance $R_\mathrm{GC}$ of a binary system, three distinct physical regimes arise across the Milky Way:
\begin{enumerate}
    \item \emph{Inner Galactic disk and bulge ($R_\mathrm{GC} \lesssim 2\,\mathrm{kpc}$, $g_\mathrm{ext} \gg A_0$):} In the strong external-field regime, the transition to MONDian behavior is heavily screened, and $q\ton{g_\mathrm{ext}/A_0}$ is suppressed---either algebraically or exponentially, depending on how rapidly $\mu\ton{x}$ approaches unity for $x \gg 1$ \citep{2011MNRAS.412.2530B}. For solar-mass primaries, this typically yields $\left\lvert Q_2^\mathrm{M}\right\rvert \lesssim 10^{-27}\,\mathrm{s^{-2}}$, making wide binaries in the inner Galaxy a direct test of the high-acceleration asymptotic tail of $\mu\ton{x}$.
    \item \emph{Solar neighborhood ($R_\mathrm{GC} \simeq 8.2\,\mathrm{kpc}$, $g_\mathrm{ext} \simeq 1.5\text{--}1.9\,A_0$):} In this intermediate regime, numerical solutions of AQUAL and QUMOND for standard interpolating functions predict $q \sim 0.03\text{--}0.11$, corresponding to $Q_2^\mathrm{M} \sim \ton{1\text{--}4}\times 10^{-26}\,\mathrm{s^{-2}}$ for $M \sim 1\text{--}2\,M_\odot$ \citep{2011MNRAS.412.2530B,2026PhRvD.114b4066P}.
    \item \emph{Outer Galactic halo and dwarf satellites ($R_\mathrm{GC} \sim 30\text{--}100\,\mathrm{kpc}$, $g_\mathrm{ext} \ll A_0$):} When the external Galactic field falls well below $A_0$, the EFE enters the weak-field regime investigated by \citet{2009MNRAS.399..474M}, where $q\ton{g_\mathrm{ext}/A_0}$ attains its largest values ($q \sim 0.1\text{--}0.3$). Consequently, for a $1\,M_\odot$ primary in the outer halo, $Q_2^\mathrm{M}$ can reach $\sim 10^{-25}\,\mathrm{s^{-2}}$---and up to $\sim \ton{2\text{--}3}\times 10^{-25}\,\mathrm{s^{-2}}$ in low-mass M-dwarf binaries ($M \sim 0.2\,M_\odot$) owing to the $M^{-1/2}$ scaling in \rfr{Q2_scaling}.
\end{enumerate}

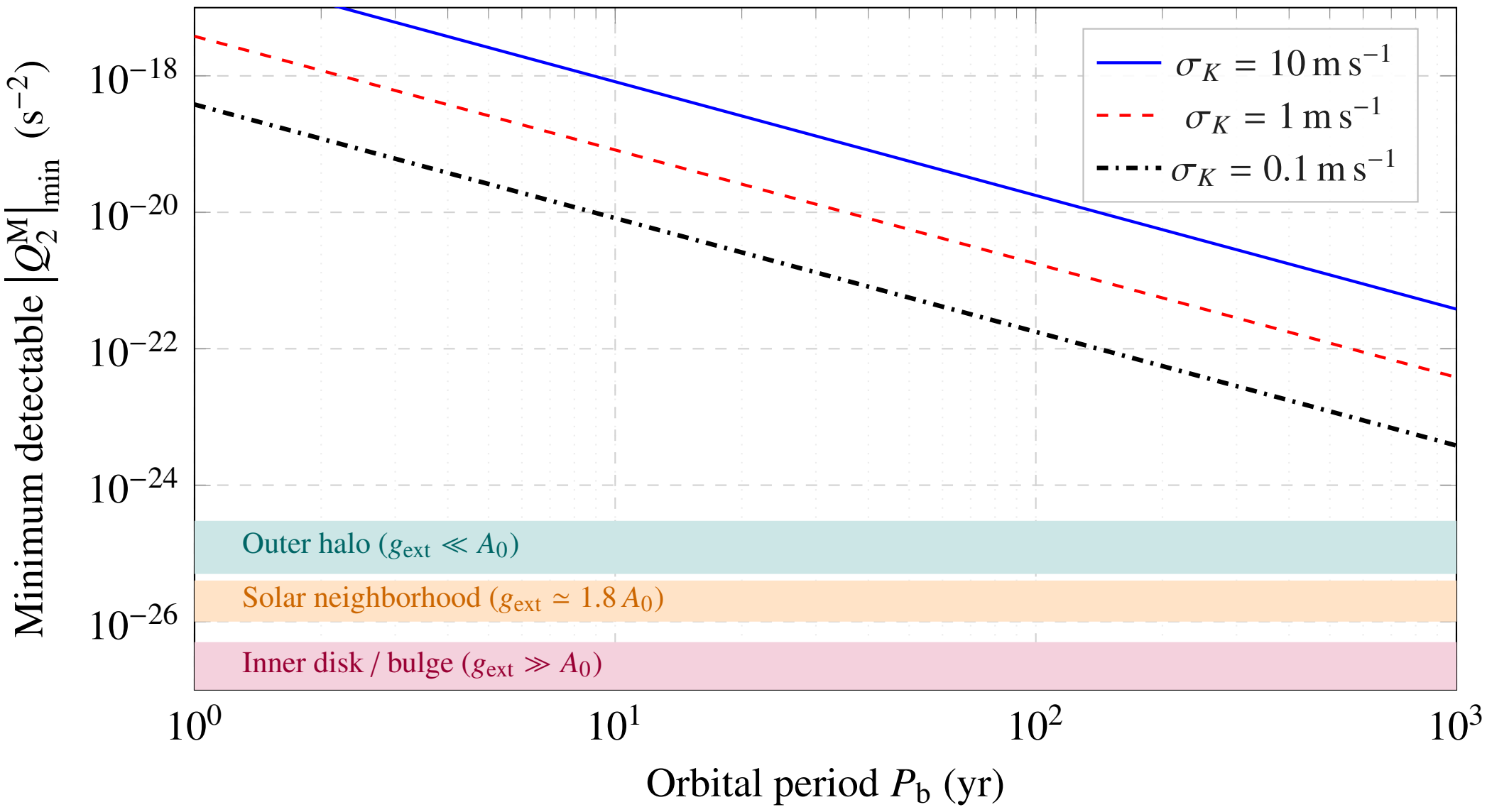
\begin{figure}[htbp]
\centering
\begin{tikzpicture}
\begin{loglogaxis}[
    width=0.84\textwidth,
    height=0.50\textwidth,
    xlabel={Orbital period $P_\mathrm{b}\ \mathrm{(yr)}$},
    ylabel={Minimum detectable $\left\lvert Q_2^\mathrm{M}\right\rvert_\mathrm{min}\ \mathrm{(s^{-2})}$},
    xmin=1, xmax=1000,
    ymin=1e-27, ymax=1e-17,
    grid=both,
    major grid style={dashed, gray!35},
    minor grid style={dotted, gray!15},
    legend pos=north east,
    legend style={font=\small, fill=white, fill opacity=0.88, draw=gray!50},
    every axis plot/.append style={thick}
]

% Theoretical MOND bands (for M ~ 0.2 - 1 Msun)
% Outer Galactic halo (g_ext << a0): ~ 5e-26 to 3e-25 s^-2
\addplot[fill=teal!20, draw=none, forget plot] coordinates {(1,5e-26) (1000,5e-26) (1000,3e-25) (1,3e-25)} \closedcycle;
\node[anchor=west, font=\scriptsize, text=teal!80!black] at (axis cs:1.2,1.3e-25) {Outer halo ($g_\mathrm{ext} \ll A_0$)};

% Solar neighborhood (g_ext ~ 1.8 a0): ~ 1e-26 to 4e-26 s^-2
\addplot[fill=orange!22, draw=none, forget plot] coordinates {(1,1e-26) (1000,1e-26) (1000,4e-26) (1,4e-26)} \closedcycle;
\node[anchor=west, font=\scriptsize, text=orange!80!black] at (axis cs:1.2,2.1e-26) {Solar neighborhood ($g_\mathrm{ext} \simeq 1.8\,A_0$)};

% Inner disk / bulge (g_ext >> a0): ~ 1e-27 to 5e-27 s^-2
\addplot[fill=purple!18, draw=none, forget plot] coordinates {(1,1e-27) (1000,1e-27) (1000,5e-27) (1,5e-27)} \closedcycle;
\node[anchor=west, font=\scriptsize, text=purple!80!black] at (axis cs:1.2,2.3e-27) {Inner disk / bulge ($g_\mathrm{ext} \gg A_0$)};

% Sensitivity curves: Q2_min = 8.2e-20 * (sigK / 1 m/s) * (Pb / 10 yr)^(-5/3)
% = 3.806e-18 * (sigK / 1 m/s) * Pb^(-5/3)
\addplot[blue, solid, domain=1:1000, samples=100] {3.806e-17 * x^(-5/3)};
\addlegendentry{$\sigma_K = 10\,\mathrm{m\,s^{-1}}$}

\addplot[red, dashed, domain=1:1000, samples=100] {3.806e-18 * x^(-5/3)};
\addlegendentry{$\sigma_K = 1\,\mathrm{m\,s^{-1}}$}

\addplot[black, dashdotted, very thick, domain=1:1000, samples=100] {3.806e-19 * x^(-5/3)};
\addlegendentry{$\sigma_K = 0.1\,\mathrm{m\,s^{-1}}$}

\end{loglogaxis}
\end{tikzpicture}
\caption{Single-orbit spectroscopic sensitivity $\left\lvert Q_2^\mathrm{M}\right\rvert_\mathrm{min}$ as a function of the binary orbital period $P_\mathrm{b}$ from \rfr{Q2_detect} (for $M_1 = M_2 = 1\,M_\odot$ and $\left\lvert\mathtt{sl}\,\mathtt{sh}\cos I\right\rvert = 0.18$) at three radial-velocity precision levels: $\sigma_K = 10\,\mathrm{m\,s^{-1}}$ (solid blue), $\sigma_K = 1\,\mathrm{m\,s^{-1}}$ (dashed red), and $\sigma_K = 0.1\,\mathrm{m\,s^{-1}}$ (dash-dotted black). The horizontal shaded bands indicate the theoretical MOND EFE predictions for $0.2\text{--}1\,M_\odot$ primaries across three Galactic environments: the outer Galactic halo ($g_\mathrm{ext} \ll A_0$, teal), the Solar neighborhood ($g_\mathrm{ext} \simeq 1.8\,A_0$, orange), and the inner Galactic disk/bulge ($g_\mathrm{ext} \gg A_0$, purple).}
\label{fig:detectability}
\end{figure}

To quantify the observational requirements needed to probe these regimes spectroscopically, let us express the net per-orbit shift $\ang{\qD K_1}$ in \rfr{DeltaK_orb} in terms of the binary component masses $M_1$, $M_2$ and the orbital period $P_\mathrm{b}$ via Kepler's third law, $K_1 = \ton{2\qp G / P_\mathrm{b}}^{1/3} M_2 \ton{M_1 + M_2}^{-2/3} \sin I / \sqe$. For a given single-orbit measurement uncertainty $\sigma_K$ (neglecting eccentricity factors of order unity), the minimum detectable quadrupole parameter scales as
\begin{align}
\left\lvert Q_2^\mathrm{M}\right\rvert_\mathrm{min} \nonumber & \simeq 8.2\times 10^{-20}\,\mathrm{s^{-2}}\ton{\rp{\sigma_K}{1\,\mathrm{m\,s^{-1}}}}\ton{\rp{P_\mathrm{b}}{10\,\mathrm{yr}}}^{-5/3} \acap
\lb{Q2_detect} & \quad \times \ton{\rp{M_1 + M_2}{2\,M_\odot}}^{2/3}\ton{\rp{M_\odot}{M_2}}\ton{\rp{0.18}{\left\lvert\mathtt{sl}\,\mathtt{sh}\cos I\right\rvert}}.
\end{align}
Figure~\ref{fig:detectability} displays the sensitivity curves from \rfr{Q2_detect} across orbital periods $P_\mathrm{b} \in \qua{1, 10^3}\,\mathrm{yr}$ for three representative radial-velocity precision benchmarks: $\sigma_K = 10\,\mathrm{m\,s^{-1}}$ (typical of archival multi-instrument datasets), $\sigma_K = 1\,\mathrm{m\,s^{-1}}$ (current ultra-stable spectrographs such as HARPS and ESPRESSO), and $\sigma_K = 0.1\,\mathrm{m\,s^{-1}}$ (next-generation extremely large telescope facilities such as ANDES on the ELT).

As shown in Figure~\ref{fig:detectability}, while short-period binaries ($P_\mathrm{b} \lesssim 10\,\mathrm{yr}$) remain several orders of magnitude away from the theoretical MOND regime, wide binaries with $P_\mathrm{b} \sim 300\text{--}1000\,\mathrm{yr}$ monitored at sub-$\mathrm{m\,s^{-1}}$ precision---especially low-mass halo binaries or systems tracked over partial orbital arcs via \rfr{DeltaK_inst}---begin to approach the upper edge of the outer-halo MOND predictions ($\left\lvert Q_2^\mathrm{M}\right\rvert \sim 10^{-25}\,\mathrm{s^{-2}}$). Combined with multi-year pulsar timing of wide compact binaries (\rfr{xdot_M}), these observations provide a complementary, purely dynamical avenue to test the spatial variation of the External Field Effect across the Galaxy.
\section{Summary and Conclusions}\lb{conclu}
We analytically calculated the long-term precessions of the Keplerian orbital elements of a test particle orbiting a massive primary acted upon by the EFE-induced quadrupolar perturbing potential arising in non-relativistic Lagrangian formulations of MOND within the strong-field regime. The resulting expressions hold true for any spatial orientation of the unit vector $\bds{\hat{s}}$ directed toward the Galactic Center, as well as for arbitrary eccentricities $e$ and inclinations $I$ of the test particle's orbit, making them directly applicable to a broad range of astrophysical systems.

When compared with the conservatively rescaled formal uncertainties $\sigma_{\dot\varpi}$ in the Solar System planetary perihelion precessions---obtained from the EPM2017 ephemerides, which neither model the MOND quadrupolar potential nor solve for $Q_2^\mathrm{M}$---these formulas yield $\left\lvert Q_2^\mathrm{M}\right\rvert \lesssim 2\times 10^{-27}\,\mathrm{s^{-2}}$ from Saturn. This bound is in good agreement with the constraint derived in a recent reduction of Cassini radiotracking data in which MOND dynamics was explicitly modeled and $Q_2^\mathrm{M}$ was estimated as a solve-for parameter.

Extending the analysis to spectroscopic observables outside the Solar System, we derived both the exact instantaneous shift $\qD K\ton{f; f_0}$ and the net per-orbit shift $\ang{\qD K}$ in the radial-velocity semi-amplitude $K$. Applied to the nearby binary system $\alpha$ Centauri AB---located at virtually the same Galactocentric distance as the Sun---the per-orbit formula yields a preliminary bound $\left\lvert Q_2^\mathrm{M}\right\rvert \lesssim \ton{0.7\text{--}2}\times 10^{-19}\,\mathrm{s^{-2}}$, whereas the long-period exoplanets 55 Cancri d and HR 5183 b give $\left\lvert Q_2^\mathrm{M}\right\rvert \lesssim 10^{-16}\,\mathrm{s^{-2}}$ and $\left\lvert Q_2^\mathrm{M}\right\rvert \lesssim 10^{-18}\,\mathrm{s^{-2}}$, respectively. Crucially, while $\ang{\qD K} \propto \cot I$ vanishes for edge-on systems ($I \to 90^\circ$) such as transiting exoplanets, the instantaneous shift $\qD K\ton{f; f_0}$ retains a non-vanishing intra-orbital $2f$ harmonic modulation that remains accessible over partial orbital arcs. Moreover, combining $\qD K\ton{f; f_0}$ with the simultaneous perturbations of the remaining osculating elements imprints a characteristic higher-harmonic ($2f$, $3f$) and secular phase-modulated drift on the total radial-velocity curve $\qD V_\mathrm{rad}\ton{f; f_0}$, breaking degeneracies with standard Keplerian fits.

We also derived the secular rate of change $\ang{\dot{x}}$ of the projected semimajor axis in binary pulsar timing. Applying this result to the wide, eccentric binary pulsar PSR B1259$-$63 yields a preliminary bound $\left\lvert Q_2^\mathrm{M}\right\rvert \lesssim 10^{-20}\,\mathrm{s^{-2}}$ over an orbital period of just $3.39\,\mathrm{yr}$, with prospects of reaching $\left\lvert Q_2^\mathrm{M}\right\rvert \lesssim 10^{-23}\text{--}10^{-22}\,\mathrm{s^{-2}}$ in clean, multi-year compact-companion pulsar binaries. Finally, our detectability analysis across different Galactic environments shows that long-baseline, sub-$\mathrm{m\,s^{-1}}$ spectroscopic monitoring of wide binaries ($P_\mathrm{b} \sim 300\text{--}1000\,\mathrm{yr}$) and precision pulsar timing across the inner disk, bulge, and outer Galactic halo will enable direct \emph{in situ} mapping of the spatial dependence of $Q_2^\mathrm{M}$ across markedly different external-field regimes.
\section*{Data availability}
No new data were generated or analysed in support of this research.
\section*{Conflict of interest statement}
I declare no conflicts of interest.
\section*{Funding}
This research received no external funding.
%\section*{Acknowledgements}
%I am grateful to Amir Siraj and William M. Folkner for important discussions and information which notably contributed to improve this paper.
%I am grateful to D. Kucharski for having provided me with important information on the measurement techniques of the spin axes of SLR satellites.

\bibliography{Megabib}{}
\end{document}